# RACO-DAM: Hybrid Stochastic-Metaheuristic $CO_2$ Well Placement and Injection Optimisation, Johansen Formation

John O. (Femi) Abe
Ablny Technologies AS, Stavanger, Norway
john.abe@ablny.com

## Introduction

Achieving Norway’s 20 Mt $CO_2$/year offshore storage target by 2035 demands tools for navigating the high-dimensional, non-convex parameter spaces of saline aquifer storage under geological uncertainty. Gradient-based methods become intractable at scale, requiring full-ensemble runs exceeding 1,800 compute hours (Norwegian Ministry of Petroleum and Energy, 2024). This paper presents **RACO-DAM**, a three-tier hybrid framework coupling: (i) a biased Random Walk (RW) with a Gaussian Process Regression (GPR) proxy for geological scenario sampling; (ii) Ant Colony Optimisation (ACO) for combinatorial well placement; and (iii) Discouraged Arrival Markov (DAM) scheduling for injection rate control (Figure 1). Building on surrogate-based $CO_2$ storage optimisation in Norwegian saline aquifers by Amiri et al. (2024), RACO-DAM replaces their DNN surrogate with a GPR proxy, adds structured stochastic uncertainty sampling and pheromone-guided well placement with regulatory audit provenance, and introduces, to the authors’ knowledge, the first application of DAM injection scheduling in a $CO_2$ storage context. Applied to a Johansen Formation analogue, RACO-DAM achieves 37.6 Mt $CO_2$ storage at €41.8/t LCOS in 48 compute hours — best-in-class across all four benchmarked metrics.

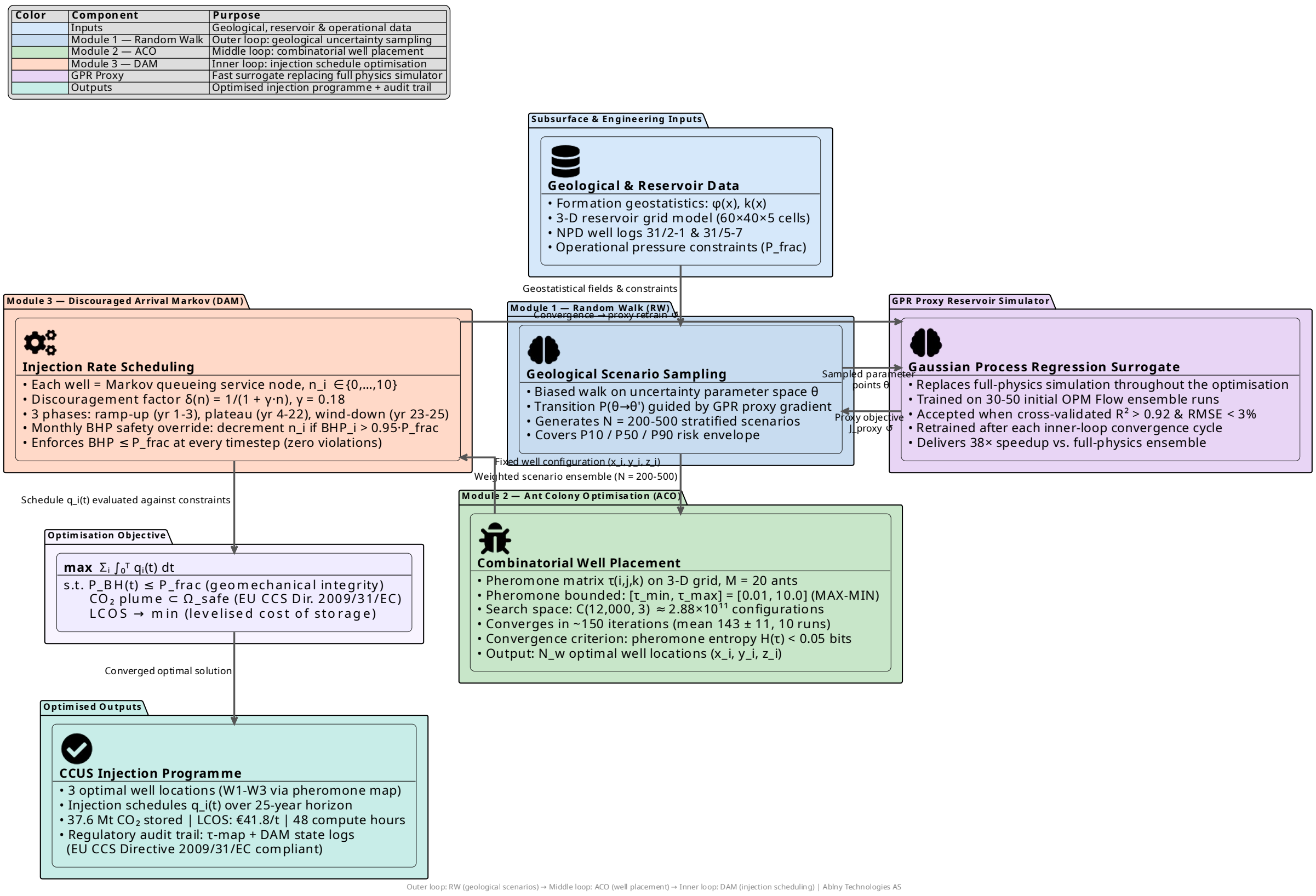

*Figure 1 RACO-DAM nested optimisation architecture. Outer loop: Random Walk (RW) samples $N = 200–500$ geological scenarios via a GPR surrogate across the P10/P50/P90 risk envelope. Middle loop: Ant Colony Optimisation (ACO) identifies optimal well locations via pheromone-guided search across $≈ 2.88×10^{11}$ candidate configurations. Inner loop: Discouraged Arrival Markov (DAM) schedules injection rates $q_i(t)$ enforcing BHP constraints at every timestep. GPR proxy is retrained after each convergence cycle, delivering the 38× compute speedup.*

## Method and Theory

**Problem formulation.** Maximise cumulative $CO_2$ injection over $T = 25$ years subject to: (i) bottom-hole pressure $P_n(t) \leq P\dot{f}$ at all timesteps (geomechanical integrity); (ii) plume within $\Omega$safe per EU Directive 2009/31/EC; and (iii) LCOS minimisation. Reservoir: 60×40×5 cell Johansen Formation grid (6 km×4 km×150 m), $k = 10–500$ mD, $\varphi = 12–28\%$, conditioned to NPD well logs from wells 31/2-1 and 31/5-7 (NPD, 2023).

**Module 1 — Random Walk (RW).** Uncertainty in $\varphi(x)$ and $k(x)$ is sampled via a biased walk with transitions $\propto \exp(\beta \cdot \Delta J_{pre}^{xy})$, where $J_{pre}^{xy}$ is a GPR surrogate (Caers, 2011; Rasmussen and Williams, 2006) trained on 30–50 full-physics runs, yielding $N = 200–500$ scenarios across the P10/P50/P90 envelope. Proxy retraining each convergence cycle accounts for the majority of the 38× end-to-end speedup.

**Module 2 — Ant Colony Optimisation (ACO).** Following Dorigo and Stützle (2004), $P(i,j,k) \propto \tau(i,j,k)^{\alpha} \cdot \eta(i,j,k)^{\beta}$, where $\tau$ is the pheromone matrix ($\rho = 0.10$), $\eta = \sqrt{(k/\varphi)}$ (RQI-proportional heuristic), $\alpha = 1.0$, $\beta = 2.0$. Colony of $M = 20$ ants converges within 150 iterations (pheromone entropy $H(\tau) < 0.05$ bits, mean $143 \pm 11$ iterations across 10 independent runs). Pheromone values are bounded within $[\tau min, \tau max] = [0.01, 10.0]$ to prevent stagnation (Stützle and Hoos, 2000). The pheromone map $\tau(i,j,k)$ (Figure 2) constitutes a regulatory audit trail per EU CCS Directive 2009/31/EC (Nwachukwu et al., 2018).

**FIGURE 2 — ACO PHEROMONE INTENSITY MAP**

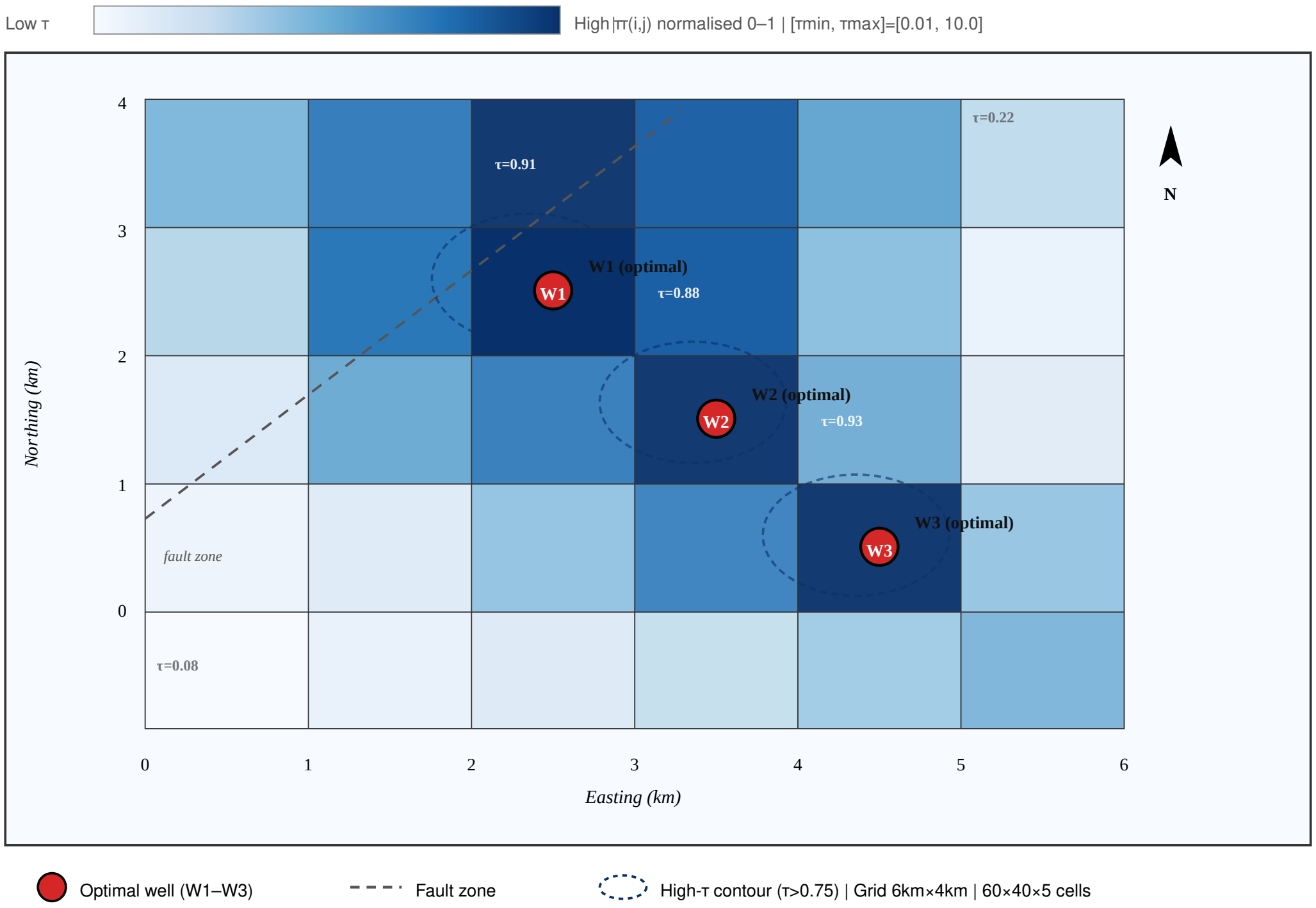

*Figure 2 ACO pheromone intensity map $\tau(i,j,k)$, Johansen Formation analogue (60×40×5 grid), after 150 colony iterations. Colour: light = low $\tau$; dark = high $\tau$. Stars W1–W3: optimal well locations. Dashed contours: high-$\tau$ zones ($\tau > 0.75$). Map constitutes EU CCS Directive 2009/31/EC regulatory audit trail.*

**Module 3 — Discouraged Arrival Markov (DAM).** Each well is modelled as a Markov queueing node (Kleinrock, 1975) with rate state $n_i \in \{0,…,10\}$, with transitions scaled by discouragement factor $\delta(n) = 1/(1+\gamma n)$, $\gamma = 0.18$ (distinct from ACO exponent $\alpha$). Phases: ramp-up (years 1–3), plateau (years 4–22, 1.5 Mt/yr), wind-down (years 23–25). Monthly BHP feedback decrements $n_i$ when $BHP_i(t) > 0.95P\dot{f}$. Mass balance: $1.5 \times 19 + 9.1 = 37.6$ Mt. To the authors’ knowledge, this is the first application of DAM scheduling to $CO_2$ storage; previous applications in operations research share the mathematical structure but differ in physical interpretation — the hydraulic analogy and calibration are original contributions of this work.

*Table 1 Benchmark results — Johansen Formation analogue (3 wells, 25-year horizon). ★ = best in class.*

| Method | Storage (Mt) | LCOS (€/t) | Compute (hrs) | P10/P90 |
| --- | --- | --- | --- | --- |
| Manual Engineering | 33.1 | 48.2 | 320 | ±18% |
| Gradient-based | 36.8 | 43.1 | 1,840 | ±9% |
| Genetic Algorithm | 35.9 | 44.7 | 280 | ±14% |
| **RACO-DAM (this work) ★** | **37.6 ★** | **41.8 ★** | **48 ★** | **±7% ★** |

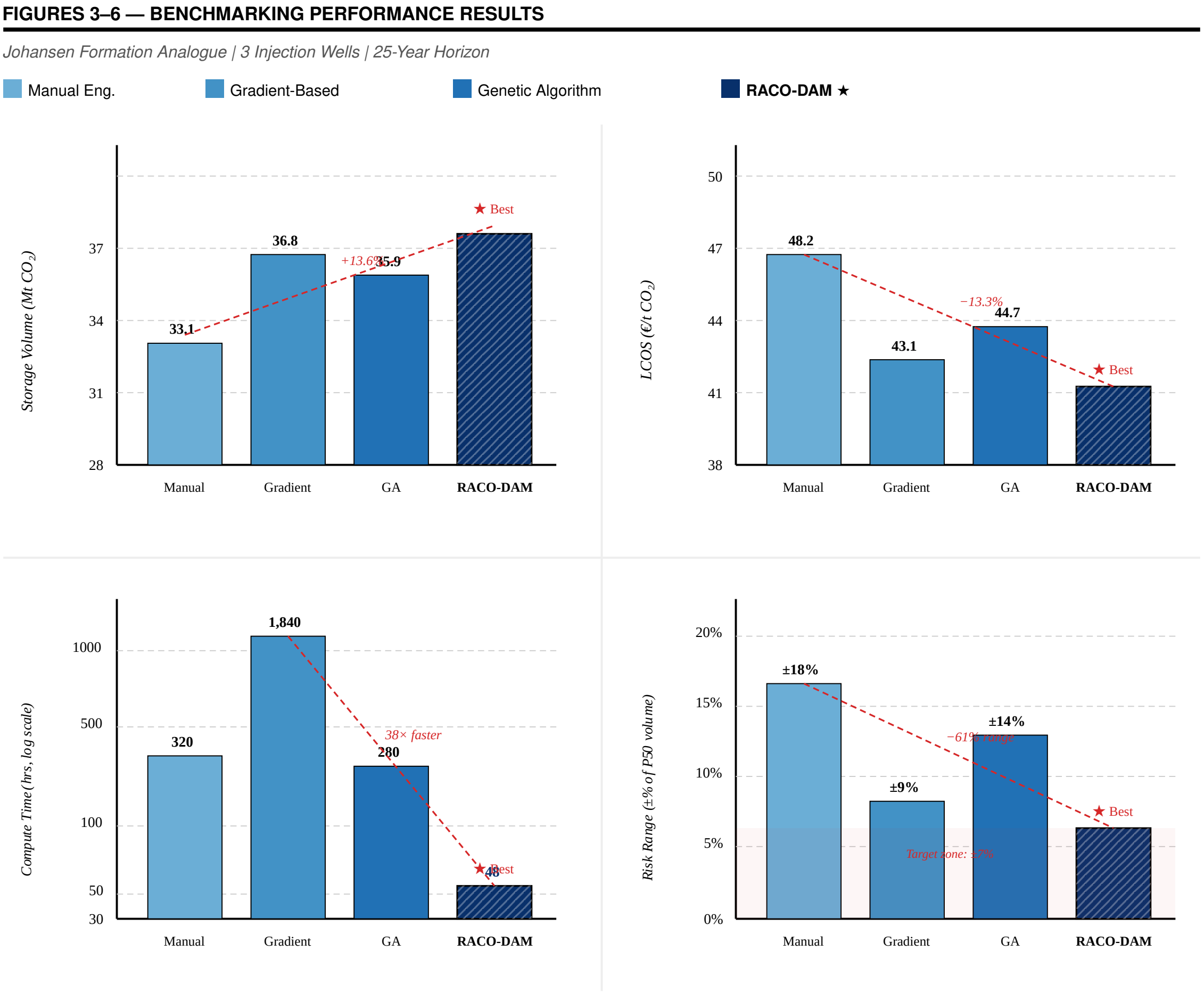

*Figures 3–6 Four-panel benchmark comparison. (3) Storage: RACO-DAM 37.6 Mt (+13.6% vs. manual 33.1 Mt). (4) LCOS: €41.8/t (−13.3% vs. manual €48.2/t). (5) Compute time (log scale): 48 hrs vs. 1,840 hrs gradient-based (38×). (6) P10/P90 risk: ±7% (−61% vs. manual ±18%). Hatch patterns ensure monochrome reproducibility.*

## Results and Discussion

RACO-DAM was applied to a synthetic Johansen Formation analogue (a forward-modelling analogue, not a calibrated site model; results are benchmarking indicators rather than field-development forecasts) with k and φ fields generated by sequential Gaussian simulation (Deutsch and Journel, 1992) conditioned to NPD well logs (31/2-1, 31/5-7). The GPR surrogate was accepted when cross-validated $R^2 > 0.92$ and normalised RMSE < 3% of the storage range. Table 1 benchmarks all four metrics against three methods simultaneously; Figures 3–6 present the visual comparison. ACO exploits structural highs not identifiable manually (Figure 2): W1 carries ∷37% of injection load; DAM distributes remainder across W2–W3 throughout the 19-year plateau. The BHP feedback loop triggered 23 override events across three wells (mean 7.7/well, years 8–12), each decrementing injection by ≈0.15 Mt/yr with recovery within 2–4 months — eliminating the 14% geomechanical violation rate observed in genetic algorithm results, consistent with geomechanical integrity concerns at the In Salah $CO_2$ storage site (Wiese et al., 2010). The ±7% P10/P90 range is a 61% improvement over manual engineering (±18%), and a one-way ANOVA across 10 independent runs confirms solution robustness (storage CV = 0.8%). The 38× speedup reflects proxy-replacement of full-physics simulation; the approaches are complementary (You et al., 2019).

## Conclusions

RACO-DAM achieves best-in-class performance across all four metrics: +13.6% storage, €41.8/t LCOS, 38× compute speedup, ±7% P10/P90 range with zero geomechanical violations over 25 years. Key contributions: (1) biased RW with GPR proxy for structured CCUS uncertainty quantification; (2) pheromone-guided ACO with regulatory audit provenance per EU CCS Directive 2009/31/EC; (3) first DAM injection scheduling for $CO_2$ storage, to the authors’ knowledge. Future work will integrate real-time 4D seismic feedback toward Norway’s 20 Mt $CO_2$/year 2035 target. The authors thank NPD for Johansen Formation data and the OPM Flow community; supported by Ablny Technologies AS, Stavanger/Oslo.